\documentclass[11pt]{article}
\usepackage[T1]{fontenc}
\usepackage[utf8]{inputenc}
\usepackage{textcomp}
\usepackage[margin=1in]{geometry}
\usepackage{amsmath,amssymb}
\usepackage{graphicx}
\usepackage{booktabs,tabularx,longtable,array}
\usepackage[labelfont=bf,labelsep=period,font=small]{caption}
\usepackage{cite}
\usepackage{setspace}
\PassOptionsToPackage{hyphens}{url}
\usepackage[hidelinks]{hyperref}
\begin{document}
\onehalfspacing
\begin{center}
{\LARGE\bfseries When can titration data identify the dose--response relationship? A causal account of the drug titration paradox\par}
\vspace{1em}
{\large Gabriel Schamberg$^{1}$, Chris Varghese$^{2}$\par}
\vspace{0.5em}
$^{1}$ Alimetry Ltd, Auckland, New Zealand\\
$^{2}$ University of Auckland, Auckland, New Zealand
\end{center}

Correspondence: 
Dr Chris Varghese, Department of Surgery, University of Auckland, Auckland, New Zealand, chris.varghese@auckland.ac.nz

Running title: A causal account of the drug titration paradox


Word count: 4,038 words.

\clearpage
\section*{Abstract}

When a drug is titrated to effect, higher doses often accompany smaller effects. This drug titration paradox has been explained in several apparently conflicting ways. We suggest that the paradox is a symptom of reading an association as the answer to a causal question about what a change in dose does to the effect. We therefore ask when titration data can identify the causal dose--response relationship, using a model that treats titration as a sequence of decisions. The model shows three sources of confounding: (1) fixed differences in sensitivity, removed by comparing each patient with themselves, (2) persistent disturbances, removed by conditioning on the recorded information behind each dose, and (3) information the titrator used but nobody recorded, which no analysis of the record can remove. Automated control raises a distinct obstacle of violating positivity. In any setting, changing the target independently of the patient and using it as an instrumental variable should in principle enable effect estimation. Published accounts of the paradox, including the control-engineering account, correspond to parts of this model. In simulations, analyses that left confounding open showed the paradox in 40\% of cases and a biased estimate with the expected sign in 53\%, whereas the instrumental-variable estimate was accurate in over 99\%. The paradox is not the root problem: all paradoxical estimates are biased, but not all biased estimates are paradoxical. Unbiased estimation requires either full knowledge of what informed each dose, with doses not fully determined by it, or target variation independent of the patient.

\section*{Introduction}

Titration to effect is the usual dosing strategy for drugs whose effects can be measured continuously and whose requirements vary widely between patients. Hypnotics are titrated to electroencephalographic indices, vasopressors to arterial pressure, and insulin to glucose. Because each dose is chosen in response to the patient's state, data collected during titration differ fundamentally from data collected under a fixed-dose design.

In data from more than 9,000 patients under anesthesia, Schnider et al. reported that higher propofol target concentrations and higher end-tidal sevoflurane concentrations were associated with higher bispectral index (BIS) values (less hypnotic effect), and that higher norepinephrine infusion rates were associated with lower arterial blood pressure~\cite{r1}. This drug titration paradox has since been observed within individual patients as well as across them~\cite{r2} (Figure 1). It has been attributed to differences in sensitivity between patients~\cite{r1,r3}, to changing surgical stimulation~\cite{r2}, and to the titration itself~\cite{r4}. The proposed remedies differ accordingly, with open disagreement about whether mixed-effects models suffice~\cite{r5,r6} and whether the dose--response relationship can be recovered from titration data at all~\cite{r2,r7}.

We suggest that these disagreements persist because the paradox itself has been treated as the problem to be solved. The paradox exists only relative to the causal belief that more drug produces more effect, a belief that no account of the paradox contests. An association is paradoxical only when it is read as the answer to a causal question, and analyses that avoid causal language, or that set aside explanatory models in favor of measures of control performance~\cite{r4}, still ask that question implicitly~\cite{r8}. The question that matters to a clinician or a drug developer is therefore not why the paradox occurs, but when and how the causal effect of a dose can be estimated from data collected during titration. The paradox is an extreme case of failing to answer that question, and an analysis that estimates the causal effect correctly resolves it by definition.

Therefore we take that causal question as the starting point. We treat titration as a sequence of decisions, use the methods of causal inference for treatments that vary over time~\cite{r9,r10}, and build a model that shows three sources of confounding separating the dose--effect association from the true causal effect. The model leads to three considerations that decide whether the causal effect of dose can be estimated from titration data:

\begin{itemize}
\item \textbf{Sequential exchangeability:} We show which sources of confounding can be removed by conditioning, and how.
\item \textbf{Positivity:} We show that automated control, by giving the same dose in the same context, leaves no dose variation to compare once the history is conditioned on, violating positivity.
\item \textbf{Instrumental variables:} We present a study design that changes the effect target independently of the patient, so that the target can serve as an instrumental variable and no conditioning is needed to recover the causal effect.
\end{itemize}

Together these considerations imply that an unbiased estimate requires either full knowledge of what informed each dose and doses that this knowledge does not fully determine (i.e., sequential exchangeability and positivity), or target variation that is independent of the patient. We simulate titration across a wide range of settings, to show how often an analysis that leaves confounding open produces the paradox and how often it produces an estimate that has the expected sign but is still wrong. We show that the published accounts of the paradox, including the control-engineering account, correspond to parts of the same model.

\begin{figure}[htbp]
\centering
\renewcommand{\thefigure}{1}
\includegraphics[width=0.8\linewidth]{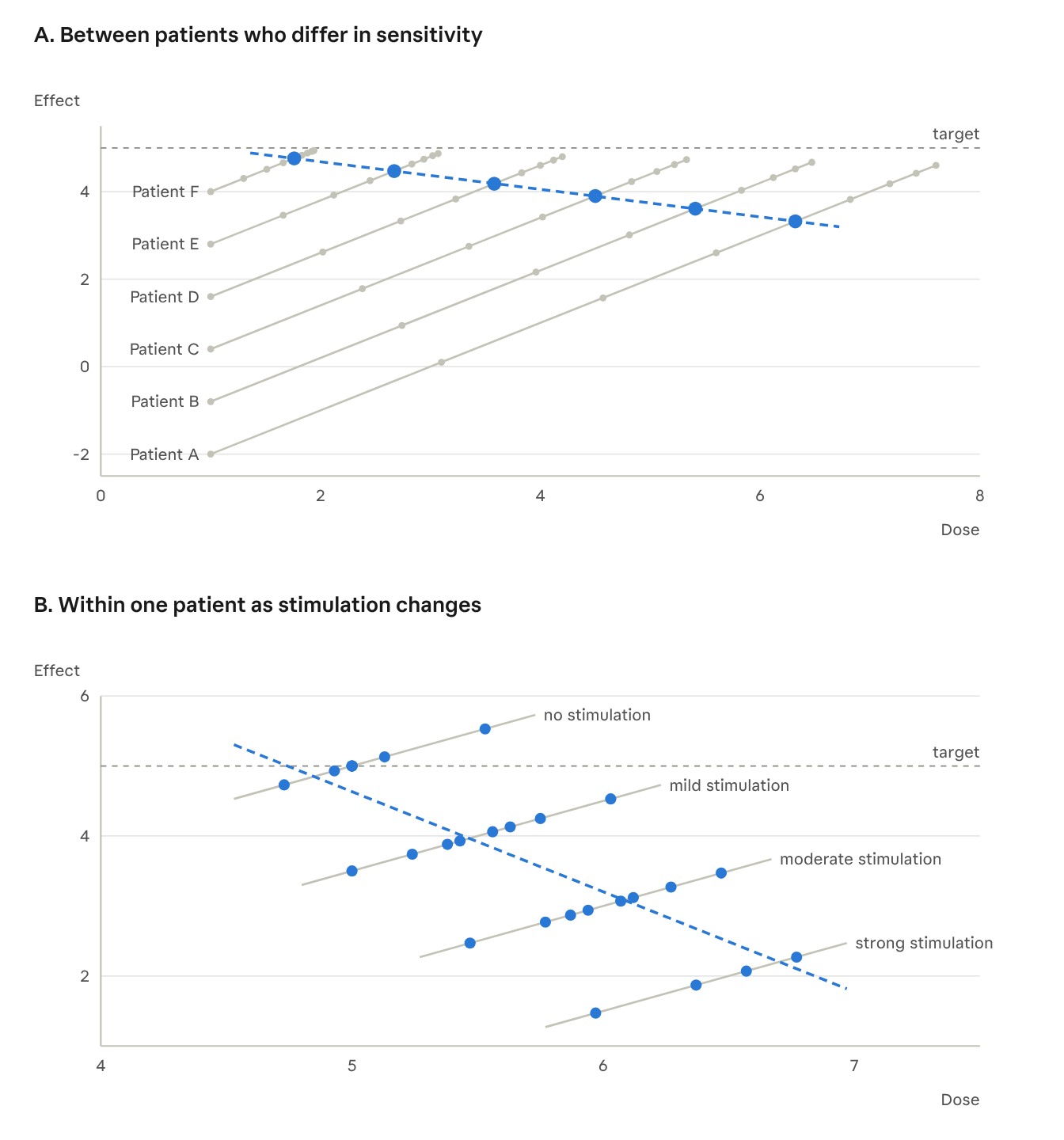}
\caption{Dose--effect relationships between and within patients under titration. (A) Six simulated patients with different sensitivities start from the same dose and are titrated toward a common target (dashed horizontal line). Gray lines and points show each patient's trajectory over nine decision points. Within each patient, effect increases with dose (slope = 1). Blue points show all patients after four dose adjustments. Across patients at that time, effect decreases with dose (dashed line, slope = $-0.31$). (B) One simulated patient is dosed while stimulation steps between four levels and lowers the effect. Gray lines join decision points at the same level of stimulation, and along each line effect increases with dose (slope = 1). Across all of the patient's decision points, effect decreases with dose (dashed line, slope = $-1.43$). Both panels show Simpson's paradox, with patients as the groups in A and levels of stimulation within one patient as the groups in B. Noise-free simulations, arbitrary units.}
\end{figure}

\section*{A causal model of titration}

Consider patient $i$ observed at decision points $n = 1, \ldots, N$. At each point the titrator, a clinician or an automated controller, chooses a dose $D_{n}$ (an infusion rate or a target concentration) and then observes an effect $Y_{n}$, such as BIS or arterial pressure, relative to a target $T_{n}$. In target-controlled infusion the concentration set by the anesthetist is the dose $D_{n}$, and $T_{n}$ is the effect target, such as a BIS range, which is often not recorded. We write $H_{n}$ for the recorded history available when $D_{n}$ is chosen, comprising earlier doses, effects, and targets, and $A_{n}$ for any information the titrator uses that is not recorded. A titration policy is a rule $D_{n} = \pi(H_{n}, A_{n}, \varepsilon_{n})$, where $\varepsilon_{n}$ is variation unrelated to the patient, such as rounding, device resolution, or individual habit.

The effect depends on the current dose and on two patient-level quantities, a fixed sensitivity $S_{i}$ and a time-varying disturbance $U_{n}$ that persists across decision points, such as the intensity of noxious stimulation. For exposition we use a linear model,

\[
Y_n = \beta D_n + S_i + U_n + e_n, \qquad U_n = \rho\, U_{n-1} + \nu_n
\]

where $e_{n}$ is measurement error, $\nu_{n}$ is an innovation (i.e., variation in the disturbance signal), and $0 \leq \rho < 1$ governs the persistence of the disturbance. The quantity we want to estimate is $\beta$, the change in effect caused by a unit change in the current dose. If patients also differ in the slope, the estimand is a weighted average of the patient-specific slopes (Appendix). The question of this paper is when $\beta$ can be identified from titration data under the assumption that the volume of data is not a limiting factor.

\subsection*{Three sources of confounding}

Dose and effect can be associated because the drug acts on the effect or because something that influenced the choice of dose also influences the effect. In a causal diagram each route of the second kind, i.e., a confounder, is a backdoor path from dose to effect~\cite{r11}. Figure 2 shows the diagram for two consecutive decision points. It contains three such paths, each a different source of confounding and so a different way for the paradox to arise.

\begin{enumerate}
\item \textbf{Fixed sensitivity} ($D_{n} \leftarrow Y_{n-1} \leftarrow S \rightarrow Y_{n}$). A sensitive patient shows a large effect, is given less drug, and continues to show a large effect. Across patients, more drug goes with less effect (Figure 1A).
\item \textbf{Persistent disturbance} ($D_{n} \leftarrow Y_{n-1} \leftarrow U_{n-1} \rightarrow U_{n} \rightarrow Y_{n}$). When stimulation increases, BIS rises, and the anesthetist increases the dose. The stimulation is still present at the next measurement, so the higher dose is again accompanied by a higher BIS (lower effect). Within a patient, more drug goes with less effect (Figure 1B).
\item \textbf{Unrecorded information} ($D_{n} \leftarrow A_{n} \leftarrow U_{n} \rightarrow Y_{n}$). The anesthetist sees the patient move, or anticipates an incision, and increases the dose before the monitor registers any change. The rising dose then accompanies a weakening effect for reasons that are not captured in the record.
\end{enumerate}

The first path arises from a fixed characteristic of the patient, whereas the other two arise from factors that vary during a case, which appear to dominate the variability of anesthetic requirements~\cite{r12}. The paradox across patients may arise through path 1, and the paradox within a patient may arise through either path 2 or path 3.

\begin{figure}[htbp]
\centering
\renewcommand{\thefigure}{2}
\includegraphics[width=\linewidth]{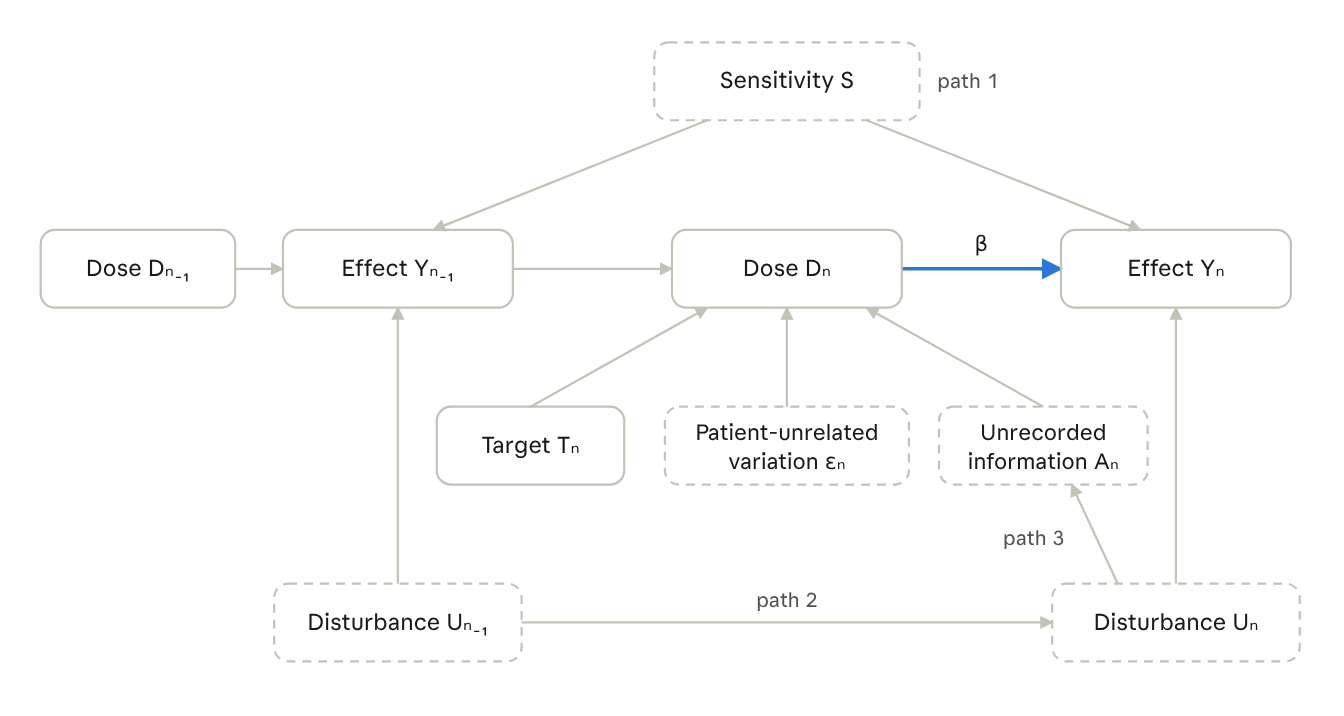}
\caption{Causal diagram of titration at two consecutive decision points. The blue arrow is the causal effect of interest. Solid boxes are variables in the record and dashed boxes are not. Paths 1 (through $S$) and 2 (through $U$) pass through the recorded $Y_{n-1}$, whereas path 3 (through $A_{n}$) passes through no recorded variable. When the target $T_{n}$ and patient-unrelated variation $\varepsilon_{n}$ are set independently of the patient's state, they affect the effect only through the dose. The arrow from $D_{n-1}$ to $D_{n}$, present under integral-type policies, is omitted for clarity.}
\end{figure}

\section*{Identifying the dose effect}

\subsection*{Sequential exchangeability}

Confounding is removed by conditioning (also called adjustment), which compares doses given in the same circumstances. The comparison is valid when, among decisions that share the variables held fixed, which dose was given is unrelated to anything else that affects the effect, a condition called sequential exchangeability~\cite{r9,r10}. It holds when every backdoor path is blocked. Each path is blocked by holding something different fixed, so the available analyses can be ordered by how much they condition on.

\subsubsection*{No conditioning}

An analysis that pools patients leaves all three paths open. This includes the cross-sectional comparisons in which the paradox was first reported. Open paths do not guarantee that the paradox will occur, but they impose very strict requirements on the data-generating process to yield unbiased estimates.

\subsubsection*{Conditioning on the patient}

Holding the patient fixed blocks path 1. If there is no persistent disturbance and no unrecorded information, patient-level sensitivity is the only confounder, and within-patient regression, or a mixed-effects model with patient-specific sensitivity, can recover $\beta$. Estimates will improve as more per-patient observations are available (Appendix)~\cite{r13}.

Comparing each patient with themselves does not block path 2, because the disturbance changes within the patient and doses rise during periods of high stimulation. This is Simpson's paradox within a patient, with periods of different stimulation as the groups. Models with between-subject variability only, or with variability that is independent between occasions, therefore remain confounded, and a large enough disturbance reverses the sign of the within-patient estimate, yielding the paradox within patients.

\subsubsection*{Conditioning on the recorded history}

Path 2 is blocked by conditioning on the information that prompted each dose ($D_{n-1}, Y_{n-1}$, and $T_{n}$). If the titrator used only recorded information, this satisfies sequential exchangeability without measuring or modeling $S$ or $U$ (Appendix), because stimulation can influence the dose only through recorded variables. In this case, the adjustment places each dose in the context of what the titrator knew at the time of deciding that dose. Path 2 can also be blocked by estimating the disturbance itself from a model of how it persists~\cite{r7}.

\subsubsection*{Limitations of adjustment}

If the titrator acted on something that was not recorded, doses given in the same recorded circumstances still differ for reasons connected with the disturbance and therefore associated with the effect. Sequential exchangeability fails in this case, and no conditioning based on the record will enable identification of $\beta$. This can be seen in Figure 2, where the path connecting the dose and effect passes through only unrecorded (dashed) variables. The remedy for path 3 has to come from outside the record.

\subsection*{Positivity}

Removing confounding alone is not sufficient to estimate the causal effect. Conditioning compares doses among decisions made on the same record, so a variety of doses must actually be given for each record. This requirement is known as positivity, and it is separate from exchangeability, in that either one can hold without the other. In ordinary clinical titration positivity is met through $\varepsilon_{n}$, the dose variation that remains once the record is fixed, because clinicians do not respond identically to identical records. When both conditions hold and the linear model is correctly specified, ordinary regression estimates the causal dose effect $\beta$ (Appendix).

An automated controller without randomization has no $\varepsilon_{n}$, and thus gives the same dose whenever the record is the same ($D_{n} = \pi(H_{n})$). With path 1 alone, only the patient is held fixed, so within-patient comparison remains valid, because each patient still receives a range of doses. With path 2 open, the recorded history has to be held fixed, and then no dose variation is left. The dose--response relationship can then be recovered only from a correctly specified model of the disturbance, which replaces the missing comparison with an assumption about how the disturbance evolves, or from dose variation that comes from outside the feedback loop. Automated control thus removes path 3, provided every input it acts on is logged, but it removes with it the variation that conditioning depends on.

\subsection*{Instrumental variables}

Conditioning fails to remove confounding when the titrator used unrecorded information, and it leaves no dose variation to compare when control is deterministic and a persistent disturbance is adjusted for. In both settings an instrumental variable analysis can in principle recover the causal effect.

If the target is changed for reasons unrelated to the patient's state, with the cleanest example being changes at random within a clinically acceptable range, each change gives rise to a change in dose. In the linear model, the change in effect that follows identifies $\beta$ even when positivity or sequential exchangeability fails. With nonlinear or heterogeneous responses it identifies a weighted average of the dose--response slope over the doses that the target changes induce (Appendix). $T_{n}$ is then an instrumental variable, and $\beta = \mathrm{Cov}(T_{n}, Y_{n})/\mathrm{Cov}(T_{n}, D_{n})$~\cite{r10}. Three assumptions are needed for this to hold: (1) the target must move the dose, (2) changes in target must be unrelated to the disturbance and to anything else that affects the effect, and (3) the target must affect the effect only through the titrated drug. A target change that also prompts other interventions (e.g., an additional opioid dose) does not qualify. Nor does a target chosen in response to the patient, or a schedule that coincides with predictable changes in stimulation.

Unlike conditioning, this remedy has to be designed into the study. In clinical trials of titrated drugs, randomizing the target rather than the dose preserves titration while supplying exogenous variation~\cite{r14,r15}. The design has a precedent in the effect-controlled trials that Ebling and Levy proposed for population pharmacodynamics, in which patients are randomized to target intensities of effect~\cite{r16}. In the Balanced trial~\cite{r14}, the group randomized to the deeper BIS target received more volatile anesthetic and had lower BIS (higher effect), the opposite of the observational association for sevoflurane~\cite{r1}. Figure 3 brings together what each kind of titration data allows.

\begin{figure}[htbp]
\centering
\renewcommand{\thefigure}{3}
\includegraphics[width=\linewidth]{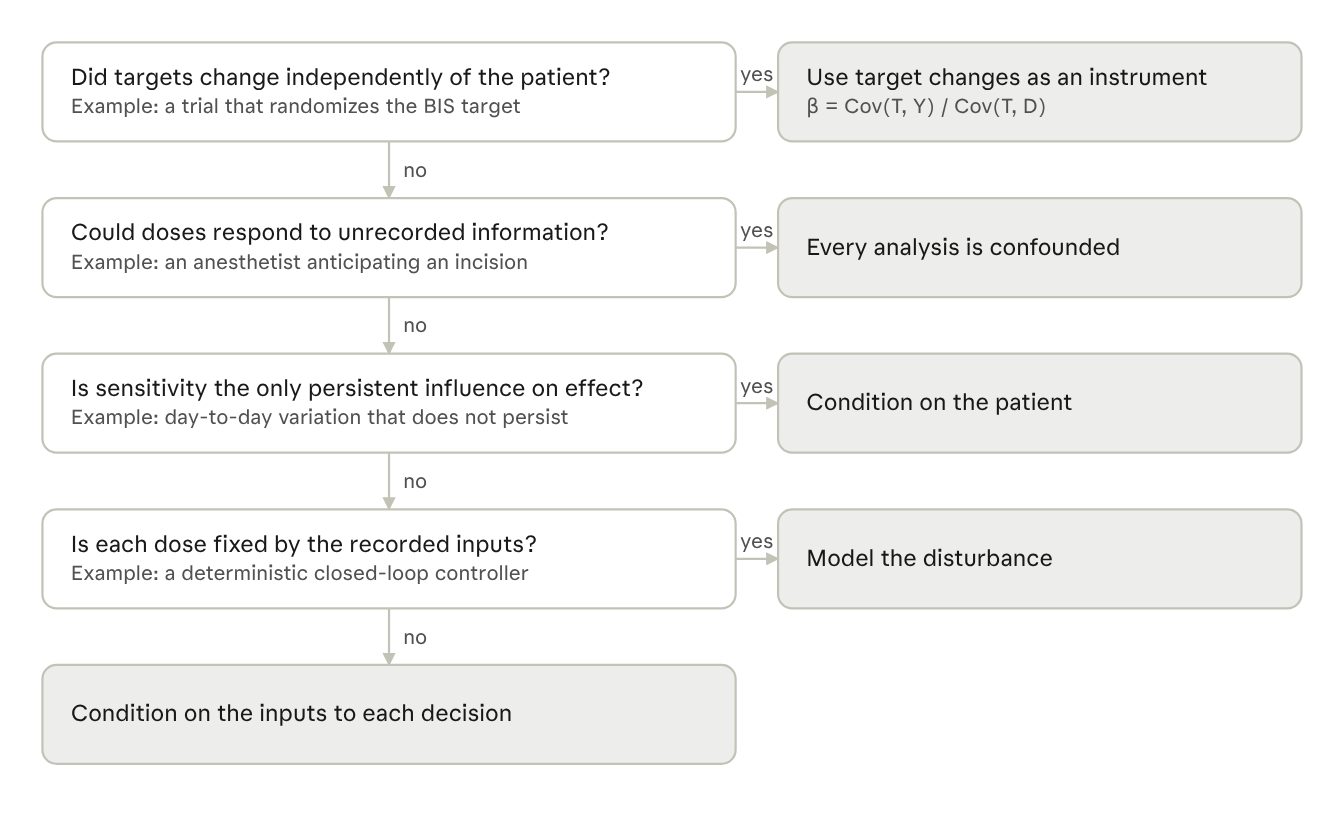}
\caption{Choosing an analysis of titration data by what informed each dose. Each question must be answered from knowledge of how the data were generated, not from the data themselves. Each outcome names the analysis that identifies $\beta$. None of the remedies at the leaves are novel concepts: conditioning on the patient~\cite{r5,r17}, conditioning on dose history~\cite{r7,r9,r10,r18}, modeling the disturbance~\cite{r7,r19}, and using the target as an instrument~\cite{r14,r15,r19}.}
\end{figure}

\section*{Simulation across titration settings}

We simulated the linear model, with a true slope of $\beta = 1$, in three settings that introduce the three sources of confounding in turn (Figure 4, Supplementary Simulation Study). In the first, patients differed only in sensitivity (path 1). The second added a persistent disturbance (path 2), and the third let the titrator act on the current disturbance without recording it (path 3). All three settings used a policy with dose variation unrelated to the patient, as a clinician would produce. In every setting the target was redrawn independently of the patient at a random tenth of decision points, so that the instrumental-variable estimate could be computed throughout. Because any single choice of parameters is arbitrary, each setting was simulated under 200 parameterizations drawn at random over wide ranges of patient heterogeneity, disturbance size and persistence, policy gain, measurement error, and target variation. To each of the resulting 600 datasets we applied pooled regression, within-patient regression, history-adjusted regression, and the instrumental-variable estimator.

Every analysis that blocked the open paths recovered $\beta$. With sensitivity alone, the within-patient and history-adjusted estimates were within 0.03 of $\beta$ in all 200 datasets, and the history-adjusted estimate stayed within 0.07 once a persistent disturbance was added. The instrumental-variable estimate was within 10\% of $\beta$ in 598 of the 600 datasets, including those with unrecorded information. Its spread about $\beta$ was widest where the target changes were smallest, so smaller perturbations require more data.

The analyses that left a path open are the more instructive. Of their 1,200 estimates, 478 (40\%) were negative and so showed the paradox, 90 (8\%) happened to fall within 10\% of $\beta$, and the remaining 632 (53\%) had the expected sign but were wrong in magnitude by more than 10\%. The paradox was common for pooled regression (424 of 600 datasets) and uncommon for the other analyses. Under a persistent disturbance, within-patient regression gave a negative slope in 15 of 200 datasets and a slope between 0 and 0.9 in 137. With unrecorded information, the history-adjusted estimate had a median of 0.61 and was negative in 17 datasets. An analysis can therefore be free of the paradox and still far from the causal effect.

\begin{figure}[htbp]
\centering
\renewcommand{\thefigure}{4}
\includegraphics[width=\linewidth]{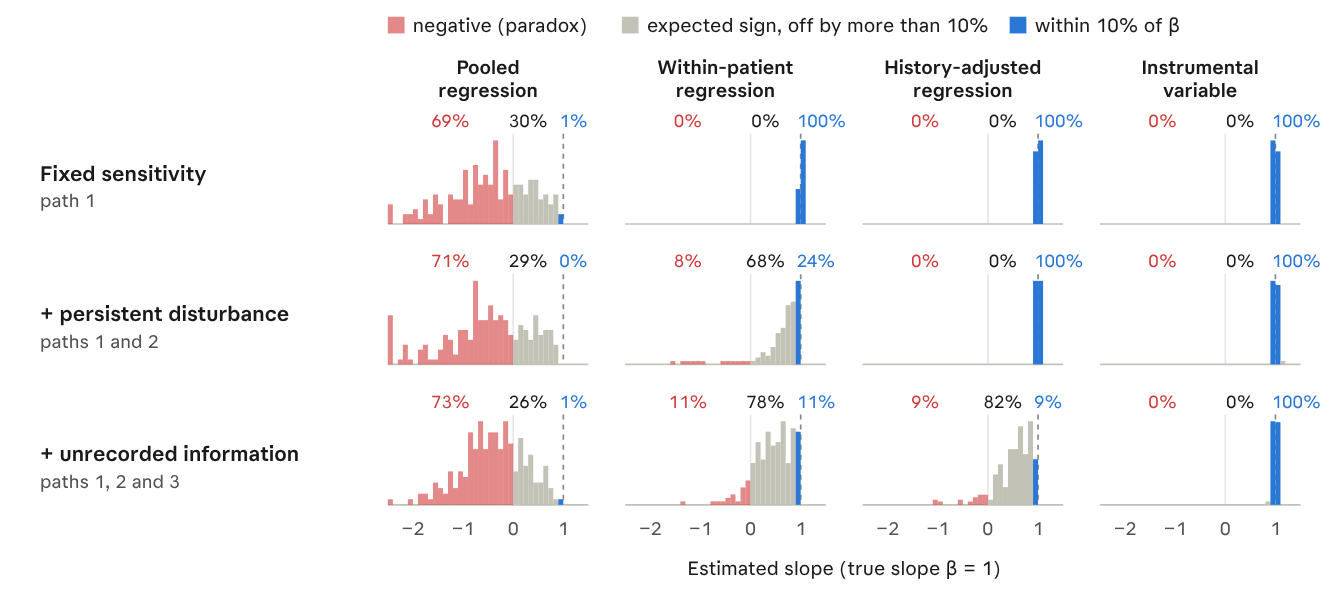}
\caption{Estimates of the dose--effect slope from four analyses in three simulated titration settings. Each panel shows the distribution of the estimate over 200 randomly drawn parameterizations, each a dataset of 1,000 patients with 200 decision points, with bars scaled to the tallest in the panel. The dashed line marks the true slope ($\beta = 1$). Red bars are negative estimates, which are the drug titration paradox, gray bars are estimates of the expected sign that differ from $\beta$ by more than 10\%, and blue bars are estimates within 10\% of $\beta$. The number above each group of bars gives the percentage of datasets in that group. Estimates below $-2.5$ are shown at $-2.5$ (14 pooled estimates). In every setting the target was redrawn independently of the patient at a random tenth of decision points.}
\end{figure}

\section*{Relation to published accounts}

Each published account of the paradox concerns part of this model, and the apparent disagreements between them follow from which part each one examined (Table 1).

The accounts that locate the paradox in differences between patients concern path 1. Schnider et al. attributed their cross-sectional finding to differences in sensitivity combined with titration toward a common target~\cite{r1}, and we previously identified it as Simpson's paradox with the patient as the stratifying variable~\cite{r3,r20}. That description is incomplete, because the patient is enough to hold fixed only when the information behind each dose has no persistent component. This was the case in the simulated insulin titration of Kristensen and Agersø, where population mixed-effects models succeeded~\cite{r5}, and it is assumed by the causal diagram of Wyffels et al.~\cite{r21}, which matches the present model but without paths 2 and 3.

The accounts that locate the paradox within a patient concern path 2. In closed-loop data with alfentanil titrated to arterial pressure, Schnider et al. found the paradox within individual patients, where a mixed-effects model did not reverse it~\cite{r2}. They concluded that mixed-effects models cannot help in this situation~\cite{r6} and that the dose--response relationship must be determined under controlled experimental conditions~\cite{r2}. The first conclusion holds for models that condition on the patient alone. The second is too strong as a general statement, because conditioning on the recorded history, or modeling how the disturbance persists, blocks the same path, as Goulooze et al. showed in simulation~\cite{r7} and as Xu et al. had anticipated for flexible-dose trials~\cite{r18}. For routine care it is nonetheless close to the truth, because unrecorded information can rarely be confidently excluded. Unrecorded information lies outside all of these accounts, and we are not aware of a published analysis that addresses it. Between-occasion variability, which Kristensen and Agersø suggested for temporary disturbances~\cite{r22}, reduced the bias in the simulations of Goulooze et al. without removing it~\cite{r7}. Their titration rule was deterministic, which, owing to the positivity argument, necessitated direct modeling of the disturbance itself.

Warnings that titration data give biased estimates of the dose effect predate the drug titration paradox. Sheiner et al. proposed patient-specific dose--response models for dose-escalation designs in 1989~\cite{r17}, and the ICH E4 guideline warned in 1994 that comparing final doses after titration to an endpoint can give a misleading dose--response curve, because only poor responders reach the highest doses~\cite{r23}. Both concern path 1, with the guideline describing confounding by sensitivity, and patient-specific models blocking it by holding the patient fixed.

\subsection*{The control-engineering account}

Sarraf and van Heusden argued that the paradox arises mainly from steady-state error under gradual titration, that faster titration can give a positive correlation and perfect titration zero correlation, and that the correlation coefficient could serve as a quality metric for automated drug delivery~\cite{r4}. Control engineering describes the causal model in other terms: the titration policy is a feedback controller, the arrow from $Y_{n-1}$ to $D_{n}$ is the feedback path, $U_{n}$ is the disturbance, and the target is the reference signal. In control engineering, a system under feedback can be identified only with a correct noise model or with external excitation~\cite{r19}, which are the disturbance model and the exogenous target changes described above. Limited excitation has been noted as an obstacle to identifying anesthetic pharmacodynamics from clinical closed-loop data~\cite{r24}, which is a practical form of the positivity problem in that there is little dose variation that the record does not already explain.

What the control view adds is attention to the policy. The policy sets only the arrows into the dose, $Y_{n-1} \rightarrow D_{n}$ and $T_{n} \rightarrow D_{n}$. It leaves the arrows out of $S$ and $U$ and the drug effect $D_{n} \rightarrow Y_{n}$ untouched, so it neither creates nor removes a backdoor path but instead changes the sign and size of the association along each path. Under gradual correction, resistant patients remain below the target, so path 1 carries a negative association and more drug goes with less effect. Under perfect control, every patient sits at the target and the effect no longer varies, so the correlation is zero although path 1 remains open. With over-correction, resistant patients overshoot the target and the association becomes positive. Path 2 behaves the same way within a patient, with $U_{n-1}$ in place of $S$. These scenarios are the negative, zero, and positive correlations described by Sarraf and van Heusden~\cite{r4}.

In a separate set of simulations, each of these three scenarios was reproduced (Supplementary Simulation Study). Throughout the simulations $\beta$ did not change, so, as Sarraf and van Heusden suggested, the correlation is not evidence about the drug. However, the correlations do not grade the titration either, because their size also depends on patient heterogeneity, the disturbance, and target variation. Under one unchanged policy in those simulations, the correlation moved from 0.41 to $-0.86$ as the spread of patient sensitivity grew. Simulations with different parameters produced a near-zero correlation under both near-perfect control and gradual control, where deviations from the target were about 60 times larger. So while a zero correlation is what perfect titration would produce~\cite{r1,r4}, it does not show that titration was perfect. As such, control performance is better assessed directly, from the size and duration of deviations from the target~\cite{r25}.

\begin{table}[htbp]
\renewcommand{\thetable}{1}
\caption{Published accounts of the drug titration paradox and the part of the causal model that each concerns. Paths 1--3 are the sources of confounding in Figure 2. The last column restates each account in the context of the causal model, using terminology that most of the original accounts did not use.}
\footnotesize
\begin{tabularx}{\linewidth}{>{\raggedright\arraybackslash}X>{\raggedright\arraybackslash}X>{\raggedright\arraybackslash}X}
\toprule
\textbf{Account} & \textbf{Finding or proposal} & \textbf{Relation to the causal model} \\
\midrule
Schnider et al.~\cite{r1}; Schamberg and Brown~\cite{r3} & Negative dose--effect association across patients, identified as Simpson's paradox & Identifies path 1. \\
\addlinespace
Kristensen and Agersø~\cite{r5} & Population model recovered the dose--response relationship in simulated insulin titration & Blocks path 1 with patient-level random effects. \\
\addlinespace
Wyffels et al.~\cite{r21} & Time-varying causal diagram with sensitivity as the only confounder & Places path 1 in a time-varying causal diagram. \\
\addlinespace
Schnider et al.~\cite{r2}; Minto and Schnider~\cite{r6} & Paradox within patients, not reversed by a mixed-effects model & Identifies path 2. \\
\addlinespace
Xu et al.~\cite{r18}; Goulooze et al.~\cite{r7} & Models that use previous exposure and response, or that model autocorrelated variability, were unbiased in simulation & Blocks path 2 by conditioning on the recorded history or by modeling the disturbance. \\
\addlinespace
Sarraf and van Heusden~\cite{r4} & Correlation is negative, zero, or positive depending on the speed of titration, and is proposed as a quality metric & Describes how the policy sets the sign and size of the association along paths 1 and 2, without opening or closing them. \\
\addlinespace
The Balanced trial~\cite{r14} & Deeper target gave more drug and more effect & Randomizes the target, a candidate instrumental variable. \\
\addlinespace
\bottomrule
\end{tabularx}
\end{table}

\section*{Discussion}

We have argued, using a single causal model, that the question to ask of titration data is under what conditions they can identify the causal effect of dose, and that the drug titration paradox is an extreme example of what an analysis produces when those conditions are not met. Conditioning on the patient and on the recorded history removes confounding by fixed sensitivity and by persistent disturbances, but not by unrecorded information. Deterministic control removes the dose variation that conditioning needs, and target changes made independently of the patient supply variation that depends on neither the record nor the titrator.

The most important consequence of the causal model is that, while every instance of the paradox is a result of confounding, not all confounding produces the paradox. An adjustment that flips an inverted dose--effect association has only made its sign match expectation, but says nothing about whether its magnitude is accurate. In our simulations, analyses that left a source of confounding open gave an estimate with the correct sign but an incorrect magnitude more often than they gave the paradox. Where the direction of an effect is not in question, as is usually the case for a drug that is titrated to effect, resolving the paradox adds little value unless the estimated magnitude can also be trusted. The uncomfortable implication is that meaningful estimates are unlikely to come from historical datasets without a detailed understanding of how they were generated, that is, of what informed each dose and of the policy or disturbance model per Figure 3. In this respect our analysis agrees in practice with Schnider et al., who concluded that routine care data allow almost no meaningful conclusions about the relationship between dose and effect~\cite{r2}, and with Luginbühl et al., who concluded that titration data cannot be used to validate pharmacodynamic models~\cite{r26}. Without the proposed causal model, however, an analysis cannot tell which source of confounding it faces or why a given adjustment fails. More importantly, the model shows that correct estimates can in principle be recovered while drugs continue to be titrated to effect, under either of two conditions: target changes made independently of the patient that are built into dosing protocols for instrumental-variable analysis, or a comprehensive record of the information that informed each dose (so long as doses still vary once that record is held fixed). Neither condition is likely to hold in a dataset unless those who generated it were aware of the conditions. As such, Schnider et al. and Luginbühl et al. are right about existing data, but future datasets need not share the limitation.

There are several limitations in the present analysis. We used a linear model to make the identification argument transparent. Real drugs have nonlinear concentration--effect relationships, effect-site delays, and carry-over of earlier doses. These change the form of the required adjustment and how the effect of a dose is defined, but not the identification conditions, which concern the information used for dosing rather than functional form. Adjustment must use the variables the titrator used, in the form they were used, and misspecifying the policy or the disturbance model can reintroduce bias~\cite{r7}. The simulations cover wide but arbitrary ranges of parameters, so the percentages we report describe those ranges and not any particular clinical setting. We did not analyze clinical records, because by the argument above such an analysis could show whether the paradox is present but, without knowledge of what informed each dose, could not show whether any estimate is accurate. Finally, we considered only the effect of dose on the titrated effect itself. When the outcome of interest is remote from it, as for norepinephrine and postoperative acute kidney injury~\cite{r27,r28}, the titrated effect is both a confounder of later doses and a mediator of earlier ones, and the estimand becomes a dosing strategy, which requires g-methods~\cite{r9,r10}.

The drug titration paradox is a property of how doses are chosen, not of the drugs themselves. Whether titration data can reveal the dose--response relationship depends on what informed each dose. That is fundamentally a causal question, and avoiding causal language does not make it go away~\cite{r8}. Asking it directly, rather than asking how to make the paradox disappear, is a step toward reliable analysis of titration data and better design of closed-loop systems and trials.

\section*{Study Highlights}

\textbf{What is the current knowledge on the topic?} When drugs are titrated to effect, dose and effect are often negatively correlated or uncorrelated. The proposed explanations of this drug titration paradox appear to conflict.

\textbf{What question did this study address?} Under what conditions can titration data identify the causal dose--response relationship, and how do published accounts of the paradox relate to them?

\textbf{What does this study add to our knowledge?} The paradox is a symptom of reading an association as a causal effect. Conditioning on the patient and on the recorded history removes confounding by fixed sensitivity and persistent disturbances, but not by unrecorded information. Automated control removes the dose variation that conditioning needs. Target changes made independently of the patient overcome both. The dose--effect correlation cannot by itself measure the quality of control.

\textbf{How might this change clinical pharmacology or translational science?} Analyses of titration data should be chosen by what informed each dose. Closed-loop systems should log their inputs and vary targets independently of the patient, and outcome studies of titrated drugs should compare dosing strategies rather than doses.

\section*{Acknowledgments}

Claude (Anthropic) was used under the authors' direction for drafting, editing, figure generation, and the simulation study. The authors conceived the study, reviewed all aspects of the paper and the associated code, and take responsibility for all content.

\section*{Funding}

This work was funded by the Health Research Council of New Zealand (25/1215).

\section*{Conflict of interest}

GS and CV are members of Alimetry Ltd, and hold IP in the field of gastrointestinal motility diagnostics.

\section*{Author contributions}

G.S. and C.V. wrote the manuscript; G.S. designed the research; G.S. performed the research; G.S. analyzed the data.]

\section*{Data availability}

No clinical data were analyzed. The code for the simulation study is provided as Supplementary Material and at \url{https://github.com/gabeschamberg/drug-titration-paradox-code}.

\clearpage
\section*{Appendix: derivations for the linear model}

Write $Y_{n} = \beta D_{n} + \xi_{n}$ with $\xi_{n} = S_{i} + U_{n} + e_{n}$, and let $X_{n}$ denote the recorded inputs to the titration policy at decision $n$. The derivations assume a common slope $\beta$. With patient-specific slopes the estimators converge to weighted averages of them.

\textbf{A1. Within-patient estimator under heterogeneity only.} If $U \equiv 0$, demeaning within patient, with $\bar{Y}_{i} = (1/N) \sum_{n=1}^{N} Y_{n}$ the mean over patient $i$'s $N$ decision points and $\bar{D}_{i}$ and $\bar{e}_{i}$ defined in the same way, gives

\[
Y_n - \bar{Y}_i = \beta\,(D_n - \bar{D}_i) + (e_n - \bar{e}_i).
\]

The dose $D_{n}$ depends on $e_{1}, \ldots, e_{n-1}$ and on $\varepsilon$ but not on $e_{n}$ or later errors, so the covariance between the demeaned dose and the demeaned error arises only through the patient means and is of order $1/N$. The within-patient estimator therefore converges to $\beta$ as the number of observations per patient $N$ increases, with a small-sample bias of the kind described for dynamic panel models~\cite{r13}.

\textbf{A2. History-adjusted estimator under a persistent disturbance.} Suppose the policy is linear in the recorded inputs,

\[
D_n = a + b^{\top} X_n + \varepsilon_n, \qquad \varepsilon_n \perp (S_i, U_n, e_n, X_n).
\]

By the Frisch--Waugh--Lovell theorem, the least-squares coefficient on $D_{n}$ in the regression of $Y_{n}$ on (1, $D_{n}, X_{n}$) converges to $\mathrm{Cov}(\tilde{D}_{n}, Y_{n})/\mathrm{Var}(\tilde{D}_{n})$, where $\tilde{D}_{n}$ is the residual from the linear projection of $D_{n}$ on (1, $X_{n}$). Here $\tilde{D}_{n} = \varepsilon_{n}$, so

\[
\operatorname{Cov}(\tilde{D}_n, Y_n) = \beta \operatorname{Var}(\varepsilon_n) + \operatorname{Cov}(\varepsilon_n, \xi_n) = \beta \operatorname{Var}(\varepsilon_n),
\]

and the estimator is consistent for $\beta$ whenever $\mathrm{Var}(\varepsilon_{n}) > 0$. No model for $S_{i}$ or $U_{n}$ is required.

\textbf{A3. Unrecorded information.} If instead $D_{n} = a + b^{\top} X_{n} + \varepsilon_{n} - \lambda U_{n}$, then $\tilde{D}_{n} = \varepsilon_{n} - \lambda \tilde{U}_{n}$, where $\tilde{U}_{n}$ is the residual from the linear projection of $U_{n}$ on (1, $X_{n}$), and the coefficient converges to

\[
\beta - \frac{\lambda \operatorname{Cov}(\tilde{U}_n, \xi_n)}{\operatorname{Var}(\varepsilon_n) + \lambda^2 \operatorname{Var}(\tilde{U}_n)},
\]

which in general differs from $\beta$ when $\lambda \neq 0$, that is, when the titrator acts on a part of the disturbance that the record does not predict.

\textbf{A4. Deterministic policies.} If $\mathrm{Var}(\varepsilon_{n}) = 0$ and $\lambda = 0$, then $\tilde{D}_{n} \equiv 0$ and the coefficient on $D_{n}$ is not identified once $X_{n}$ is held fixed. The within-patient estimator of A1 does not hold $X_{n}$ fixed. It remains available when $U \equiv 0$, because the dose still varies with earlier measurement errors.

\textbf{A5. Exogenous targets.} If $T_{n}$ is independent of ($S_{i}, U_{n}, e_{n}$), then $\mathrm{Cov}(T_{n}, \xi_{n}) = 0$ and

\[
\operatorname{Cov}(T_n, Y_n) = \beta \operatorname{Cov}(T_n, D_n), \qquad \beta = \frac{\operatorname{Cov}(T_n, Y_n)}{\operatorname{Cov}(T_n, D_n)},
\]

provided $\mathrm{Cov}(T_{n}, D_{n}) \neq 0$, which holds whenever the policy responds to the target. With nonlinear or heterogeneous responses the ratio estimates a weighted average of the dose--response slope over the doses that the target changes induce. The same argument applies to the deviations of $T_{n}, D_{n}$, and $Y_{n}$ from each patient's means, which remove $S_{i}$ from the error and so give a more precise estimate, and the simulations use the ratio in this within-patient form.

\clearpage
\section*{Supplementary Simulation Study}

\subsection*{Methods}

We simulated the model of the main text with $\beta = 1$ in three settings, all under a proportional policy of the kind a clinician might follow, $D_{n} = D_{0} + k(T_{n} - Y_{n-1}) + \varepsilon_{n} - \lambda U_{n}$, with $D_{0} = 3$. In A, patients differed only in sensitivity ($U \equiv 0$ and $\lambda = 0$). B added a persistent disturbance, and C let the titrator anticipate the current disturbance ($\lambda > 0$). A positive $U$ adds to the measured effect, so a titrator who anticipates it gives less drug. In every setting each patient's target started at a draw from $N$(5, $\sigma_T^2$) and was redrawn from the same distribution at a random 10\% of decision points, independently of the patient.

Each setting was simulated under 200 parameterizations, with every parameter drawn independently from a uniform distribution over the range in Table S1. Each parameterization gave one dataset of 1,000 patients observed at 210 decision points, of which the first 10 were discarded. The datasets were made large so that the spread of an estimate across parameterizations reflects the parameterization and not sampling error.

{\footnotesize
\renewcommand{\thetable}{S1}
\begin{longtable}{>{\raggedright\arraybackslash}p{0.500\linewidth}>{\raggedright\arraybackslash}p{0.180\linewidth}>{\raggedright\arraybackslash}p{0.180\linewidth}}
\caption{Ranges from which the parameters of each simulated dataset were drawn. All datasets used $\beta = 1$.}\\
\toprule
\textbf{Parameter} & \textbf{Range} & \textbf{Settings} \\
\midrule
\endfirsthead
\toprule
\textbf{Parameter} & \textbf{Range} & \textbf{Settings} \\
\midrule
\endhead
\bottomrule
\endlastfoot
Standard deviation of sensitivity $S$ & 0.5 to 4 & A, B, C \\
\addlinespace
Standard deviation of measurement error $e$ & 0.2 to 1 & A, B, C \\
\addlinespace
Standard deviation of target draws $\sigma_T$ & 0.5 to 2 & A, B, C \\
\addlinespace
Gain $k$ of the proportional policy & 0.2 to 0.9 & A, B, C \\
\addlinespace
Standard deviation of dose variation unrelated to the patient $\varepsilon$ & 0.1 to 0.6 & A, B, C \\
\addlinespace
Persistence $\rho$ of the disturbance & 0.5 to 0.95 & B, C \\
\addlinespace
Standard deviation of the innovation $\nu$ & 0.2 to 1 & B, C \\
\addlinespace
Anticipation $\lambda$ & 0.1 to 1 & C \\
\addlinespace
\end{longtable}
}

For each dataset we computed the Pearson correlation between dose and effect and four estimates of $\beta$. These were (1) pooled least-squares regression of $Y_{n}$ on $D_{n}$, (2) within-patient regression with patient fixed effects, (3) regression of $Y_{n}$ on $D_{n}, D_{n-1}, Y_{n-1}$, and $T_{n}$, termed history-adjusted, and (4) the instrumental-variable ratio $\mathrm{Cov}(T_{n}, Y_{n})/\mathrm{Cov}(T_{n}, D_{n})$, computed from deviations from each patient's means (Appendix, A5). An estimate was classed as showing the paradox if it was negative, as accurate if it lay within 10\% of $\beta$ (from 0.9 to 1.1), and otherwise as having the expected sign but being biased. Simulations were run in Python 3 with NumPy.

\subsection*{Results}

Table S2 gives the estimates behind Figure 4. Across the 600 datasets, all with the same pharmacology, the dose--effect correlation ranged from $-0.94$ to 0.88.

{\footnotesize
\renewcommand{\thetable}{S2}
\begin{longtable}{>{\raggedright\arraybackslash}p{0.160\linewidth}>{\raggedright\arraybackslash}p{0.130\linewidth}>{\raggedright\arraybackslash}p{0.210\linewidth}>{\raggedright\arraybackslash}p{0.090\linewidth}>{\raggedright\arraybackslash}p{0.150\linewidth}>{\raggedright\arraybackslash}p{0.090\linewidth}}
\caption{Estimates of $\beta$ by setting and analysis over 200 parameterizations each. The last three columns count datasets.}\\
\toprule
\textbf{Setting} & \textbf{Analysis} & \textbf{Median (2.5th to 97.5th percentile)} & \textbf{Negative} & \textbf{Expected sign, more than 10\% from $\beta$} & \textbf{Within 10\% of $\beta$} \\
\midrule
\endfirsthead
\toprule
\textbf{Setting} & \textbf{Analysis} & \textbf{Median (2.5th to 97.5th percentile)} & \textbf{Negative} & \textbf{Expected sign, more than 10\% from $\beta$} & \textbf{Within 10\% of $\beta$} \\
\midrule
\endhead
\bottomrule
\endlastfoot
A, fixed sensitivity & Pooled & $-0.39$ ($-2.14$ to 0.85) & 137 & 61 & 2 \\
\addlinespace
A & Within-patient & 1.00 (1.00 to 1.01) & 0 & 0 & 200 \\
\addlinespace
A & History-adjusted & 1.00 (0.99 to 1.01) & 0 & 0 & 200 \\
\addlinespace
A & Instrumental variable & 1.00 (0.99 to 1.01) & 0 & 0 & 200 \\
\addlinespace
B, with persistent disturbance & Pooled & $-0.47$ ($-2.71$ to 0.78) & 141 & 59 & 0 \\
\addlinespace
B & Within-patient & 0.77 ($-1.03$ to 0.97) & 15 & 137 & 48 \\
\addlinespace
B & History-adjusted & 1.00 (0.98 to 1.02) & 0 & 0 & 200 \\
\addlinespace
B & Instrumental variable & 1.00 (0.97 to 1.05) & 0 & 1 & 199 \\
\addlinespace
C, with unrecorded information & Pooled & $-0.38$ ($-1.75$ to 0.69) & 146 & 53 & 1 \\
\addlinespace
C & Within-patient & 0.49 ($-0.43$ to 0.95) & 22 & 157 & 21 \\
\addlinespace
C & History-adjusted & 0.61 ($-0.40$ to 0.94) & 17 & 165 & 18 \\
\addlinespace
C & Instrumental variable & 1.00 (0.96 to 1.03) & 0 & 1 & 199 \\
\addlinespace
\end{longtable}
}

The two instrumental-variable estimates that fell outside 10\% of $\beta$ were 1.15 and 0.81. The spread of the instrumental-variable estimate narrowed as the target changes grew. Its 2.5th to 97.5th percentile range was 0.97 to 1.03 for $\sigma_T$ between 0.5 and 1, 0.97 to 1.03 between 1 and 1.5, and 0.98 to 1.02 between 1.5 and 2, with largest errors of 0.19, 0.07, and 0.09. The same ratio computed without removing patient means was also centered on $\beta$, with a median of 1.00 in every setting, but was less precise, falling within 10\% of $\beta$ in 519 of the 600 datasets.

Published reports of the paradox come from data in which targets were not varied. Repeating the simulations with every target fixed at 5 left the instrument unavailable and changed the other results little. The pooled estimate was negative in 137, 148, and 157 of 200 datasets in settings A, B, and C, the within-patient estimate in setting B was negative in 33, and the history-adjusted estimate in setting C was negative in 12. The analyses that blocked every open path remained within 10\% of $\beta$ in every dataset.

The three settings all include dose variation unrelated to the patient, so positivity holds in each. To check the instrumental-variable estimate where it does not, we also simulated two deterministic policies, both with the persistent disturbance of setting B and parameters drawn from the ranges in Table S1. The first was the policy of setting B with $\varepsilon$ removed (100 parameterizations). The second was an integral controller of the kind used in closed-loop systems, $D_{n} = D_{n-1} + k(T_{n} - Y_{n-1})$, with $k$ drawn between 0.1 and 1 (200 parameterizations). Under both policies the history-adjusted regression could not be estimated, because the dose was an exact linear function of the adjusted variables, and the instrumental-variable estimate was within 10\% of $\beta$ in 99 of the 100 and all of the 200 datasets. The pooled estimate was negative in 82 of the 100 datasets under the first policy and in none under the integral controller (median 0.22). Integral action brings every patient to the target whatever their sensitivity, so that the dose varies with sensitivity while the effect does not, and path 1 then carries almost no association between dose and effect.

\subsection*{Dose--effect correlation and control performance}

Further runs compared the dose--effect correlation with control performance, measured as the root-mean-square deviation of the effect from its target. They used fixed parameters, a fixed target of 5, and 100 simulated trials of 200 patients with 60 decision points, of which the first 10 were discarded. We report medians and 2.5th to 97.5th percentiles across trials.

In the first set, a proportional policy ($k = 0.5$, standard deviations of 0.3 for $\varepsilon$ and 0.5 for $e$, no disturbance) was unchanged and only the spread of patient sensitivity varied. With a standard deviation of $S$ of 0.5, 1, 2, and 4, the correlation was 0.41 (0.37 to 0.44), $-0.03$ ($-0.10$ to 0.03), $-0.57$ ($-0.62$ to $-0.52$), and $-0.86$ ($-0.88$ to $-0.85$), with deviations from target of 1.53, 1.63, 2.00, and 3.06. The sign changed although the policy did not, because the dose variation that does not come from sensitivity carries the true positive slope and dominates when heterogeneity is small. A proportional rule leaves a steady offset, and with $D_{0} = 3$ the average patient settles about 1.3 below the target. The deviations from target include this offset.

In the second set, three configurations gave a correlation near zero. Under near-perfect control (integral controller with $k = 0.9$, a standard deviation of $e$ of 0.01, and no disturbance) the correlation was 0.00 and the deviation from target 0.013. Under gradual control with a persistent disturbance (integral controller with $k = 0.3, \rho = 0.9$, and a standard deviation of $\nu$ of 0.5) they were 0.05 (0.04 to 0.06) and 0.84. Under the proportional policy with targets that differed between patients (standard deviation 2.5), the negative association along path 1 and the positive association from the targets canceled, and they were 0.01 ($-0.13$ to 0.15) and 2.61. A correlation of zero therefore accompanied deviations from target that differed by a factor of more than 100.

Finally, a deterministic integral controller that over-corrects ($k = 1.5$) made the dose--effect correlation positive, both over the first 11 decisions (0.43, 0.41 to 0.46) and in steady state (0.35, 0.32 to 0.37). Unless stated, these runs used standard deviations of 2 for $S$ and 0.5 for $e$.

\end{document}